\documentclass[aps,prl,reprint,amsmath,amssymb]{revtex4-2}
\usepackage{graphicx} 

\usepackage{bm}

\usepackage[colorlinks=true,linkcolor=blue,citecolor=blue,urlcolor=blue]{hyperref} 

\usepackage{color}

\begin{document}

\title{
Nonrelativistic Magnetization from Static Local Rotation in Altermagnets
}

\author{Yuuki Ogawa and Satoru Hayami}
\affiliation{Graduate School of Science, Hokkaido University, Sapporo 060-0810, Japan}

\begin{abstract} 
We predict net magnetization induced by static internal lattice rotation in altermagnets without spin--orbit coupling. 
Spin-point-group analysis identifies an active spin electric-toroidal dipole as the criterion for this linear response in subsets of $d$-, $g$-, and $i$-wave altermagnets, including cases where linear piezomagnetism is forbidden. 
Microscopic calculations for a tetragonal $g$-wave model demonstrate magnetization linear in the rotation and parallel to the N\'eel vector. 
These results establish a rotational magnetomechanical response distinct from coupling to symmetric strain.
\end{abstract}
\maketitle

\begin{figure}[t]
    \centering
    \includegraphics[width=1.0\linewidth]{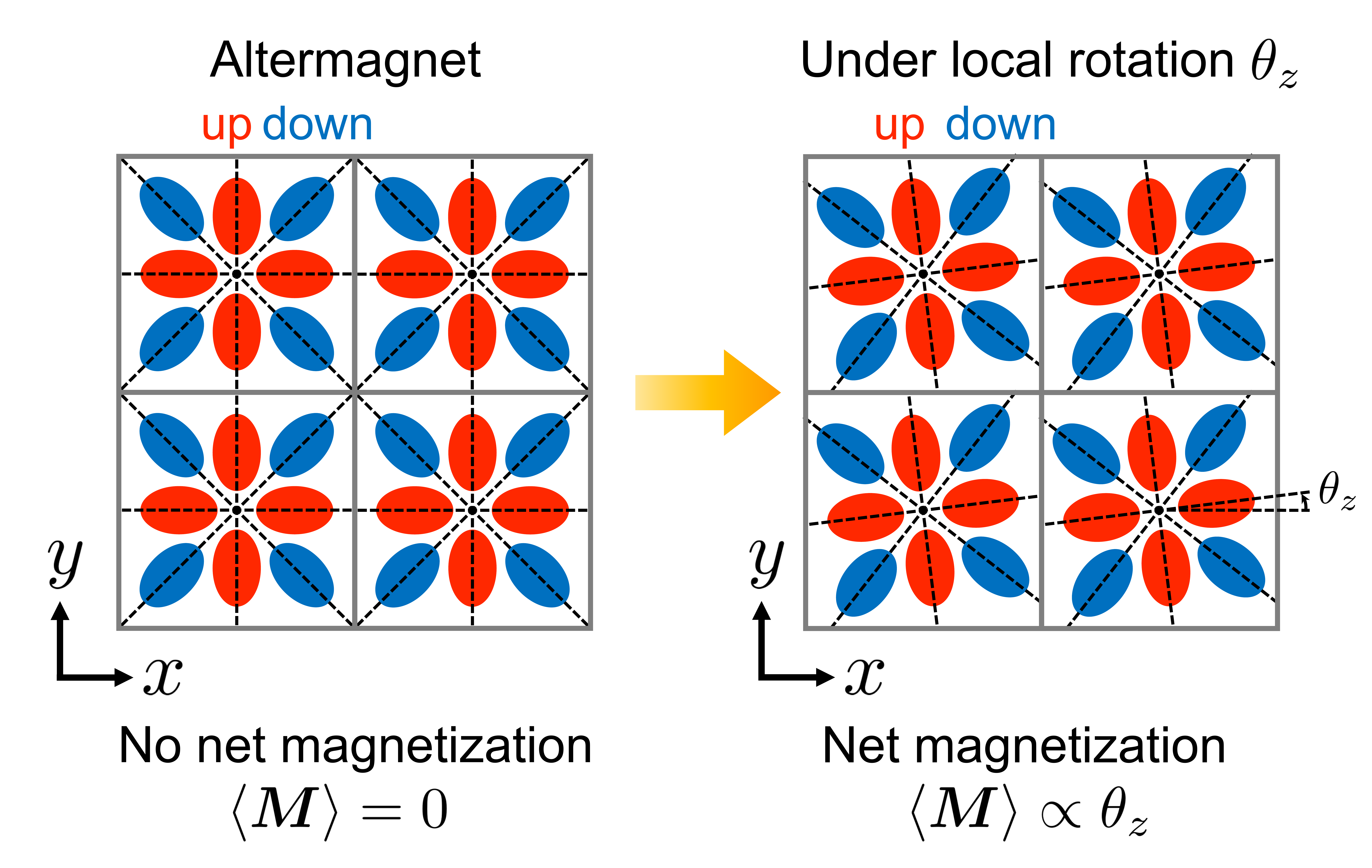}
    \caption{
    Schematic illustration of nonrelativistic magnetization induced by local rotation in an altermagnet with an active spin electric-toroidal dipole. 
    }
    \label{fig:Local_rotation}
\end{figure}

Momentum-dependent spin splitting can emerge in collinear antiferromagnets with vanishing net magnetization, even in the absence of spin--orbit coupling (SOC)~\cite{Sandratskii1979,Sandratskii1981, Noda2016,Okugawa2018,Ahn2019,Naka2019,Hayami_YK2019,Hayami_PhysRevB.102.144441,Yuan2020,Naka_PhysRevB.103.125114,Yuan2021PRMat,Yuan2021PRB}.
Such magnets are now known as altermagnets~\cite{Gonzalez-Hernandez2021,Smejkal2022PRX1,Smejkal2022PRX3,Smejkal2022PRX4}.
They break both the symmetry combining time reversal $\mathcal T$ with a translation $\tau$ and the combined space-time inversion symmetry $\mathcal{PT}$.
Their spin splitting is even in momentum, with its leading momentum dependence defining the $d$-, $g$-, and $i$-wave classes~\cite{Hayami_YK2019,Smejkal2022PRX3,Misawa2026_CrSb}.
These electronic structures support nonrelativistic responses, including electrically driven spin currents~\cite{Ahn2019,Naka2019,Gonzalez-Hernandez2021}.
Lattice deformation offers another route to spin control through piezomagnetism, in which strain induces a net magnetization~\cite{Ma2021,Zhu2024,Aoyama2024,Wu2024}.
The symmetry conditions and microscopic mechanisms of nonrelativistic piezomagnetism have been investigated~\cite{McClarty_PhysRevLett.132.176702,Yershov2024,Ogawa2025,Naka2025,Khodas2026}.

The symmetry of the altermagnetic state determines how it couples to symmetric strain.
For example, a $d$-wave spin splitting of the form $k_xk_y\sigma$ allows a magnetization linear in the pure shear strain $\epsilon_{xy}$, where $\sigma$ denotes the spin component along the collinear magnetic axis~\cite{Hayami_YK2019,Ogawa2025}.
By contrast, a $g$-wave altermagnet exhibits a quadratic piezomagnetic response, while its linear response is forbidden without SOC~\cite{Ogawa2025}.
These constraints concern symmetric strain, whereas the displacement gradient also contains an antisymmetric component describing local rotation.
A simple shear deformation generally contains both components.
Here, we consider an internal rotation within the unit cell rather than a rigid rotation of the entire crystal.

This internal rotation transforms as a time-reversal-even axial vector and thus has the same symmetry as the electric-toroidal dipole characterizing ferroaxial order~\cite{Hlinka2016,Hayashida2020,cheong2021permutable, Kimura2026Ferroaxial}.
Ferroaxial order corresponds to a uniform ordering of local rotational degrees of freedom and does not require either spatial inversion or time-reversal symmetry breaking.
Ferroaxial domains have been directly visualized in $\mathrm{NiTiO_3}$~\cite{Hayashida2020}. 
The symmetry of ferroaxial order enables unconventional responses such as longitudinal spin-current generation and nonlinear magnetostriction~\cite{Hayami_doi:10.7566/JPSJ.91.113702,Kirikoshi2023Rotational}.
Electronic responses to local lattice rotation have also been investigated in ferroaxial systems~\cite{Uchino2026Ferroaxial}.
The coupling of internal rotation to magnetic order can therefore obey selection rules distinct from those of symmetric strain.
This distinction motivates investigating whether local rotation can induce a linear magnetization in $g$- and $i$-wave altermagnets where nonrelativistic linear piezomagnetism is forbidden.

In this Letter, we show that a static local rotation within the unit cell can induce a nonrelativistic net magnetization in altermagnets, as illustrated in Fig.~\ref{fig:Local_rotation}.
Using collinear spin-point-group symmetry and the spin-multipole representation~\cite{ogawa2026nonrelativistic,Ogawa2026_SPGclassification}, we derive the conditions for this response and identify the $d$-, $g$-, and $i$-wave altermagnetic classes in which it is allowed.
Whereas linear and quadratic piezomagnetic responses to symmetric strain are associated with even-rank spin electric multipoles~\cite{Ogawa2025,Ogawa2026_SPGclassification}, the rotational response is allowed when a spin electric-toroidal dipole is active.
Consequently, some $g$- and $i$-wave altermagnets allow local-rotation-induced magnetization even when nonrelativistic linear piezomagnetism is forbidden.
Microscopic calculations for a tetragonal $g$-wave altermagnet without SOC demonstrate a magnetization linear in the local rotation $\theta_z$ and parallel to the N\'eel vector.
Our results establish local rotation as a distinct symmetry channel for nonrelativistic magnetization beyond conventional coupling to symmetric strain.

We first establish the symmetry condition for local-rotation-induced magnetization in the absence of SOC. 
Without SOC, spin and real-space rotations are independent, and the symmetry relevant to uniform physical responses is described by a spin point group (SPG).
Its elements are denoted by $[S\,\|\,R]$, where $S$ and $R$ act in spin and real space, respectively~\cite{Naish1962,Kitz1965,Brinkman1966_spinwave,Brinkman1966,Litvin1973,Litvin_Opechowski1974,Litvin1977}.
Spatial inversion $\mathcal P$ is represented by $[E\,\|\,I]$, while time reversal $\mathcal T$ is represented by $[\theta\,\|\,E]$, with $\theta$ denoting spin-space inversion; as an antiunitary operation, time reversal also reverses momentum.
Spin group symmetry has recently been used to analyze electronic and magnetic structures, excitations, and response tensors in the nonrelativistic limit~\cite{Liu2022, Watanabe2024, Xiao2024, Chen2024, Jiang2024, Yang2024, Chen2025, Song2025, SciPostPhys.18.3.109, Etxebarria2025,Xiao2026_TensorSymmetry, Elcoro2026Automatic, Liu2026, Yu2026_FINDSPINGROUP, Nomoto2026, Elcoro2026_arXiv:2606.19254}.

For the collinear magnetic states considered here, with spin-polarization direction $\bm n$, the SPG is expressed as the direct product of the spin-only group $\mathcal G_{\rm SO}^{\infty}$ and the nontrivial SPG $\mathcal G_{\rm NT}$,
\begin{align}
\mathcal{G}=\mathcal{G}_{\rm SO}^{\infty}\times\mathcal{G}_{\rm NT},
\label{eq:SPG}
\end{align}
where 
$\mathcal{G}_{\rm SO}^{\infty} = {\rm SO}(2) \rtimes \{ [E \,\|\, E], [\theta  2_{\perp\bm{n}} \,\|\, E] \}$.
Here, ${\rm SO}(2)$ describes arbitrary spin rotations about $\bm n$, and $2_{\perp\bm n}$ is a $\pi$ spin rotation about an axis perpendicular to $\bm n$.
The combined operation $[\theta 2_{\perp\bm n}\,\|\,E]$ leaves the collinear magnetic moments unchanged.
Since this spin-only group is common to collinear magnetic states, the remaining symmetry constraints on their nonrelativistic responses are determined by $\mathcal G_{\rm NT}$.

For the non-unitary nontrivial SPGs relevant to $\mathcal{T}\tau$-breaking collinear antiferromagnets,
\begin{align}
\mathcal G_{\rm NT}
=
[E \,\|\, \bm H]
+
[\theta \,\|\, \bm G-\bm H],
\label{eq:nontrivial_SPG}
\end{align}
where $\bm G$ is the underlying crystallographic point group and $\bm H$ is its halving unitary subgroup. 
Among these nontrivial SPGs, those lacking $\mathcal{PT}$ symmetry, i.e., $I\notin\bm G-\bm H$ and hence $[\theta\,\|\,I]\notin\mathcal G_{\rm NT}$, describe altermagnets.
The operations $[\theta\,\|\,R]$ relate opposite-spin sectors and constrain their momentum-dependent spin splitting.
The $d$-, $g$-, and $i$-wave classes and their allowed nonrelativistic responses can thus be classified using $\mathcal G_{\rm NT}$~\cite{Smejkal2022PRX3,Ogawa2026_SPGclassification}.

\renewcommand{\arraystretch}{1.8}
\begin{table*}[htb!]
\begin{center}
\caption{
Classification of all collinear SPGs for $d$-, $g$-, and $i$-wave altermagnetic (AM) states according to whether linear local-rotation-induced magnetization (LRM) and the linear piezomagnetic effect (PZM) are symmetry-allowed without SOC. 
``Spin splitting" denotes the two-dimensional (2D) or three-dimensional (3D) momentum dependence of the altermagnetic spin splitting. 
The corresponding nontrivial SPGs are listed, and check marks indicate allowed responses.
\label{table:altermag}
}
\begin{tabular}{|c|c|c|@{\hspace{3mm}}c@{\hspace{3mm}}|@{\hspace{3mm}}c@{\hspace{3mm}}|} 
\hline\hline
AM type
& Spin splitting
& Nontrivial SPG  $\mathcal{G}_{\mathrm{NT}}$  
& LRM
& PZM
\\ 
\hline
$d$-wave 
& 2D
& 
${}^{\bar{1}} 4 / {}^1 m {}^1 m {}^{\bar{1}} m $, 
${}^{\bar{1}} 4 {}^1 m {}^{\bar{1}} m$,   
${}^{\bar{1}} \bar{4} {}^1 2 {}^{\bar{1}} m$, 
${}^{\bar{1}} \bar{4} {}^{\bar{1}} 2 {}^1 m$, 
${}^{\bar{1}} 4 {}^1 2 {}^{\bar{1}} 2$, 
${}^{\bar{1}} 4 / {}^1 m$,
${}^{\bar{1}} \bar{4}$,
${}^{\bar{1}} 4$ 
& 
& \checkmark
\\  
& 2D
& ${}^{\bar{1}} m {}^{\bar{1}} m {}^1 m$,
${}^{\bar{1}} 2 {}^{\bar{1}} 2 {}^1 2$,
${}^{\bar{1}} m {}^{\bar{1}} m {}^1 2$,
${}^1 m {}^{\bar{1}} m {}^{\bar{1}} 2$,
${}^{\bar{1}} 2 / {}^{\bar{1}} m $,
${}^{\bar{1}} m $, 
${}^{\bar{1}} 2 $
& \checkmark
& \checkmark
\\ 
\hline 
$g$-wave 
& 3D
& 
${}^{\bar{1}} 6 / {}^{\bar{1}} m {}^1 m {}^{\bar{1}} m$,
${}^{\bar{1}} 6 {}^1 m {}^{\bar{1}} m $,
${}^{\bar{1}} \bar{6} {}^{\bar{1}} m {}^1 2$, 
${}^{\bar{1}} \bar{6} {}^1 m {}^{\bar{1}} 2$,
${}^{\bar{1}} 6 {}^1 2 {}^{\bar{1}} 2$,
${}^{\bar{1}} 6 / {}^{\bar{1}} m $,
${}^{\bar{1}} \bar{6} $,
${}^{\bar{1}} 6 $
& 
& 
\\ 
& 3D
& 
${}^1 \bar{3} {}^{\bar{1}} m$,
${}^1 3 {}^{\bar{1}} m$,
${}^1 3 {}^{\bar{1}} 2$
& \checkmark
& 
\\
& 2D
& 
${}^1 4 / {}^1 m {}^{\bar{1}} m {}^{\bar{1}} m$,
${}^1 4 {}^{\bar{1}} m {}^{\bar{1}} m$,
${}^1 \bar{4} {}^{\bar{1}} 2 {}^{\bar{1}} m$,
${}^1 4 {}^{\bar{1}} 2 {}^{\bar{1}} 2$
& \checkmark
& 
\\
\hline
$i$-wave
& 3D
& ${}^{\bar{1}} 4/{}^1 m {}^1 \bar{3} {}^{\bar{1}} 2/{}^{\bar{1}} m$, 
${}^{\bar{1}} \bar{4} {}^1 3 {}^{\bar{1}} m$, 
${}^{\bar{1}} 4 {}^1 3 {}^{\bar{1}} 2$
&  
& 
\\
& 2D
& 
${}^1 6/{}^1 m {}^{\bar{1}} m {}^{\bar{1}} m$, 
${}^1 6 {}^{\bar{1}} m {}^{\bar{1}} m$, 
${}^1 \bar{6} {}^{\bar{1}} m {}^{\bar{1}} 2$,
${}^1 6 {}^{\bar{1}} 2 {}^{\bar{1}} 2$
& \checkmark
& 
\\ 
\hline \hline 
\end{tabular}
\end{center}
\end{table*}

To characterize magnetic order and physical responses under SPGs, we employ the spin multipole representation~\cite{ogawa2026nonrelativistic, Ogawa2026_SPGclassification}. 
Because spin and real-space transformations are independent, orbital multipoles and their spin counterparts generally belong to different irreducible representations.
For collinear order, we define a spin multipole by multiplying the corresponding orbital multipole by the longitudinal spin component,
\begin{align}
X_{lm}^{\rm(s)}
\equiv
\sigma X_{lm}^{\rm(o)},
\qquad
\sigma= {\bm n} \cdot {\bm \sigma},
\label{eq:spin_multipole}
\end{align}
where $X=Q,M,T,G$ denotes electric, magnetic, magnetic-toroidal, and electric-toroidal multipoles, respectively. 
Since $\sigma$ is even under spatial inversion $\mathcal P$ and odd under time reversal $\mathcal T$, a spin multipole has the same inversion parity as its orbital counterpart but the opposite time-reversal parity. 
The spin-only symmetry $[\theta 2_{\perp\bm n}\,\|\,E]$ permits spin electric and spin electric-toroidal multipoles to become active, meaning that they belong to the totally symmetric representation of the ordered state~\cite{ogawa2026nonrelativistic,Ogawa2026_SPGclassification}.
In particular, the leading spin electric multipoles characterizing $d$-, $g$-, and $i$-wave altermagnetism have ranks 2, 4, and 6, respectively.
Even-rank spin electric multipoles also characterize the allowed linear and nonlinear piezomagnetic responses to symmetric strain~\cite{Ogawa2025,Ogawa2026_SPGclassification}.

We now consider the general symmetry of a local lattice rotation. 
For a continuum displacement field $\bm u(\bm r)$, the symmetric part of the displacement gradient defines the strain tensor, $\epsilon_{ij}=(\partial_i u_j+\partial_j u_i)/2$, while its antisymmetric part defines the local rotation,
\begin{align}
\bm\theta(\bm r)
=
\frac{1}{2}
\nabla \times\bm u(\bm r).
\label{eq:local_rotation}
\end{align}
The local rotation $\bm\theta(\bm r)$ is an axial vector that is even under both spatial inversion and time reversal. 
It therefore transforms as the rank-1 orbital electric-toroidal (ET) multipole~\cite{Hayami2024,Uchino2026Ferroaxial},
\begin{align}
\bm\theta
\ \leftrightarrow\
\bm G^{\rm(o)} = \left( G_x^{\rm(o)}, G_y^{\rm(o)}, G_z^{\rm(o)} \right),
\label{eq:orbitalET}
\end{align}
since an orbital ET multipole of rank $l$ has parity $(\mathcal P,\mathcal T)=[(-1)^{l+1},+1]$.
The internal ligand rotation considered below is a distinct structural coordinate with the same axial symmetry.
In the microscopic model, $\theta_z$ measures this rotation relative to the magnetic-site lattice (Fig.~\ref{fig:Local_rotation}).

The corresponding spin ET dipole is
\begin{align}
G_i^{\rm(s)} = \sigma G_i^{\rm(o)},
\label{eq:spinET}
\end{align}
which is even under $\mathcal P$ and odd under $\mathcal T$. 
The longitudinal spin magnetization, $\langle M_S\rangle=\bm n\cdot\langle\bm M\rangle$, transforms as $\sigma$.
Since $\bm\theta$ transforms as $\bm G^{\rm(o)}$, the contraction $\bm G^{\rm(s)}\cdot\bm\theta$ has the symmetry of $\langle M_S\rangle$~\cite{Ogawa2026_SPGclassification}:
\begin{align}
\langle M_S\rangle
\ \leftrightarrow\
G_x^{\rm(s)}\theta_x
+
G_y^{\rm(s)}\theta_y
+
G_z^{\rm(s)}\theta_z.
\label{eq:spinET_magnetization}
\end{align}
Equation~(\ref{eq:spinET_magnetization}) expresses a symmetry correspondence, rather than a quantitative relation between expectation values~\cite{Hayami_PhysRevB.108.L140409}: a linear magnetization response to $\theta_i$ is allowed when the corresponding component $G_i^{\rm(s)}$ is active under $\mathcal G_{\rm NT}$. 
This criterion determines whether the response is symmetry-allowed, while its magnitude depends on microscopic details.

This criterion also constrains the collinear antiferromagnetic states that can exhibit the response.
As a uniform time-reversal-odd multipole, $G_i^{\rm(s)}$ is forbidden by $\mathcal T\tau$.
Its even inversion parity also makes it odd under $\mathcal{PT}$, excluding the response in $\mathcal{PT}$-symmetric antiferromagnets.
An active spin ET dipole therefore requires both symmetries to be broken, as in the altermagnetic class considered here.
Their absence alone is not sufficient: the remaining spin-point-group operations determine whether any spin ET-dipole component is active.

The rotational response obeys selection rules distinct from those of conventional linear piezomagnetism.
Symmetric strain decomposes into an isotropic scalar and a traceless rank-2 tensor, transforming as orbital electric monopole and quadrupole components, respectively, whereas $\bm\theta$ transforms as an orbital ET dipole~\cite{Hayami2024}.
Their couplings to the longitudinal spin magnetization are therefore characterized by different spin multipoles.
An active spin ET dipole can consequently allow Eq.~(\ref{eq:spinET_magnetization}) even when all linear piezomagnetic couplings to symmetric strain are forbidden~\cite{Ogawa2026_SPGclassification,Khodas2026}.

We apply these criteria systematically to all collinear SPGs corresponding to $d$-, $g$-, and $i$-wave altermagnets. 
Table~\ref{table:altermag} lists their nontrivial SPGs $\mathcal G_{\rm NT}$ and classifies whether local-rotation-induced magnetization and the (linear) piezomagnetic effect are symmetry-allowed. 
The classification reveals local-rotation-induced magnetization in a class of $d$-, $g$-, and $i$-wave altermagnets and, importantly, identifies cases in which an active spin ET dipole permits the rotational response while the linear piezomagnetic response is forbidden, such as $g$- and $i$-wave altermagnets. 
This establishes local rotation as a symmetry channel for nonrelativistic magnetization distinct from symmetric strain.

We next demonstrate local-rotation-induced magnetization in a microscopic model of a tetragonal $g$-wave altermagnet.
Its nontrivial SPG, $\mathcal G_{\rm NT}={}^1 4{}^{\bar1}m{}^{\bar1}m$, allows the spin ET-dipole component $G_z^{\rm(s)}$ (Table~\ref{table:altermag}).
We consider $p_x$ and $p_y$ electrons described by the tight-binding Hamiltonian $H=H_{\rm hop}+H_{\rm MF}$, with
\begin{align}
H_{\rm hop}
&=
\sum_{ij,\alpha\beta,\mu\nu}
\left[
E_{\mu\nu}^{i\alpha,j\beta}
+
\delta E_{\mu\nu}^{i\alpha,j\beta} (\theta_z)
\right]
c_{i\alpha\mu}^{\dagger}c_{j\beta\nu},
\label{eq:model_hop}
\\
H_{\rm MF}
&=
h\sum_{i,\mu}
\left(
c_{i{\rm A}\mu}^{\dagger}\bm n\cdot\bm\sigma \, c_{i{\rm A}\mu}
-
c_{i{\rm B}\mu}^{\dagger}\bm n\cdot\bm\sigma \, c_{i{\rm B}\mu}
\right).
\label{eq:model_mf}
\end{align}
Here, $c_{i\alpha\mu} = {}^t (c_{i\alpha\mu\uparrow}, c_{i\alpha\mu\downarrow}) $ is a two-component electron annihilation operator,
$i$ and $\alpha$ label unit cells and sublattices, respectively, and $\mu\in\{p_x,p_y\}$ labels the orbitals.
The parameter $h$ is the antiferromagnetic mean-field amplitude, and the unit vector $\bm n$ specifies the N\'eel-vector direction.
The hopping amplitudes $E_{\mu\nu}^{i\alpha,j\beta}$ for the undeformed lattice are parametrized using the Slater--Koster form~\cite{Slater1954}.
We introduce $\delta E_{\mu\nu}^{i\alpha,j\beta}(\theta_z)$ phenomenologically to account for changes in the effective hopping amplitudes induced by local rotations of the nonmagnetic ligands surrounding the magnetic sites.
We focus on rotations about the $z$ axis, parametrized by $\theta_z$,
with the symmetric-strain component set to zero, as illustrated in Fig.~\ref{fig:Local_rotation}.  
The hopping remains spin independent, and SOC is absent throughout.
Details of the lattice geometry, hopping parameters, and their rotation-induced modulation are provided in the Supplemental Material~\cite{suppl}.

\begin{figure}[t]
\centering
\includegraphics[width=1.0\linewidth]{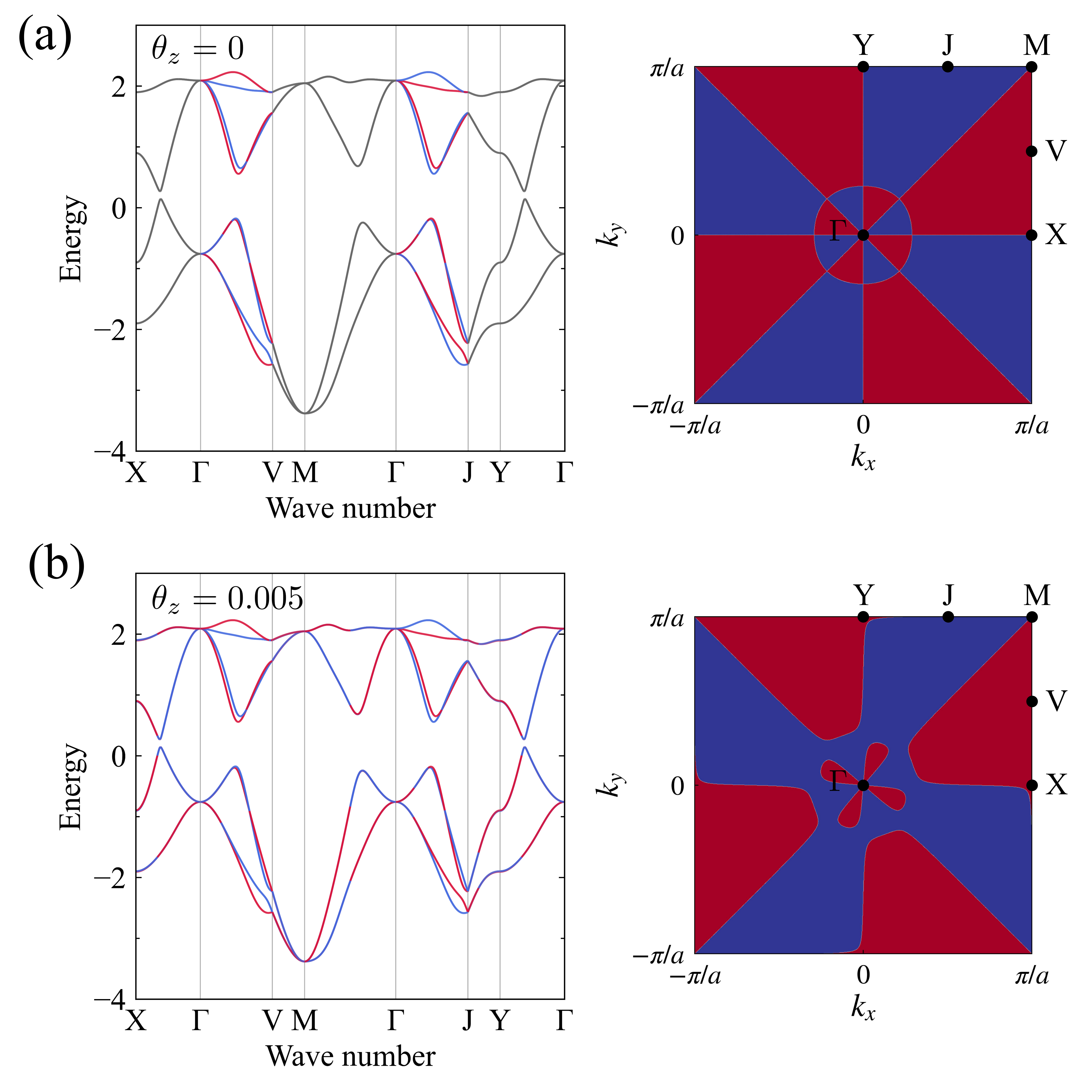}
\caption{
Band structures (left) and momentum-resolved spin polarization of the lowest band (right) in the tetragonal $g$-wave altermagnet: (a) $\theta_z=0$ and (b) $\theta_z=0.005$.
Red and blue denote spin-up and spin-down states with respect to the N\'eel vector $\bm n$, respectively, while gray indicates spin-degenerate states.
}
\label{fig:bands}
\end{figure}

Figure~\ref{fig:bands} compares the band structures and momentum-resolved spin polarization of the lowest band for $\theta_z=0$ and $0.005$.
The undistorted system has spin-reversing symmetries $[\theta\,\|\,IC_{2[100]}]$, $[\theta\,\|\,IC_{2[010]}]$, $[\theta\,\|\,IC_{2[110]}]$, and $[\theta\,\|\,IC_{2[1\bar10]}]$.
These operations relate opposite-spin states at symmetry-related momenta, enforcing zero net spin polarization after Brillouin-zone integration.
A finite $\theta_z$ breaks these symmetries while preserving the fourfold rotation, reducing the nontrivial SPG from
${}^1 4 {}^{\bar{1}}m{}^{\bar{1}}m = [E \,\|\, 4] + [\theta \,\|\, 4mm -4] $ 
to
${}^1 4 = [E \,\|\, 4]$.
The resulting nontrivial SPG contains only spin-preserving operations, allowing a uniform spin magnetization.
The accompanying change in the momentum-resolved spin polarization is shown in Fig.~\ref{fig:bands}(b).

We calculate the induced spin magnetization per unit cell as
\begin{align}
\langle\bm M\rangle
&=
-g\mu_{\rm B}\frac{1}{N}\sum_{n,\bm k}
\langle n {\bm k}|\bm s| {n \bm k}\rangle
f(\varepsilon_{n\bm k}),
\label{eq:magnetization}
\end{align}
where $| n{\bm k}\rangle$ and $\varepsilon_{n\bm k}$ are the eigenstate and eigenenergy of $H$ for band $n$ at momentum $\bm k$, and $N$ is the number of unit cells.
The dimensionless spin operator is
$\bm s= \rho_0 \otimes \tau_0 \otimes \bm\sigma/2$,
where $\rho_0$ and $\tau_0$ denote the identity matrices in the sublattice and atomic-orbital spaces, respectively.
Here, $g$ is the spin $g$ factor, $\mu_{\rm B}$ is the Bohr magneton, and
$f(\varepsilon)=[e^{(\varepsilon-\mu)/(k_{\rm B}T)}+1]^{-1}$
is the Fermi distribution function at temperature $T$ and chemical potential $\mu$.
Using $-t_\sigma$ as the energy unit, where $t_\sigma$ is the nearest-neighbor hopping parameter with $\sigma$ symmetry, we set $h/(-t_\sigma)=0.5$, $k_{\rm B}T/(-t_\sigma)=10^{-3}$, and $\mu/(-t_\sigma)=0.85$.

\begin{figure}[t]
\centering
\includegraphics[width=1.0\linewidth]{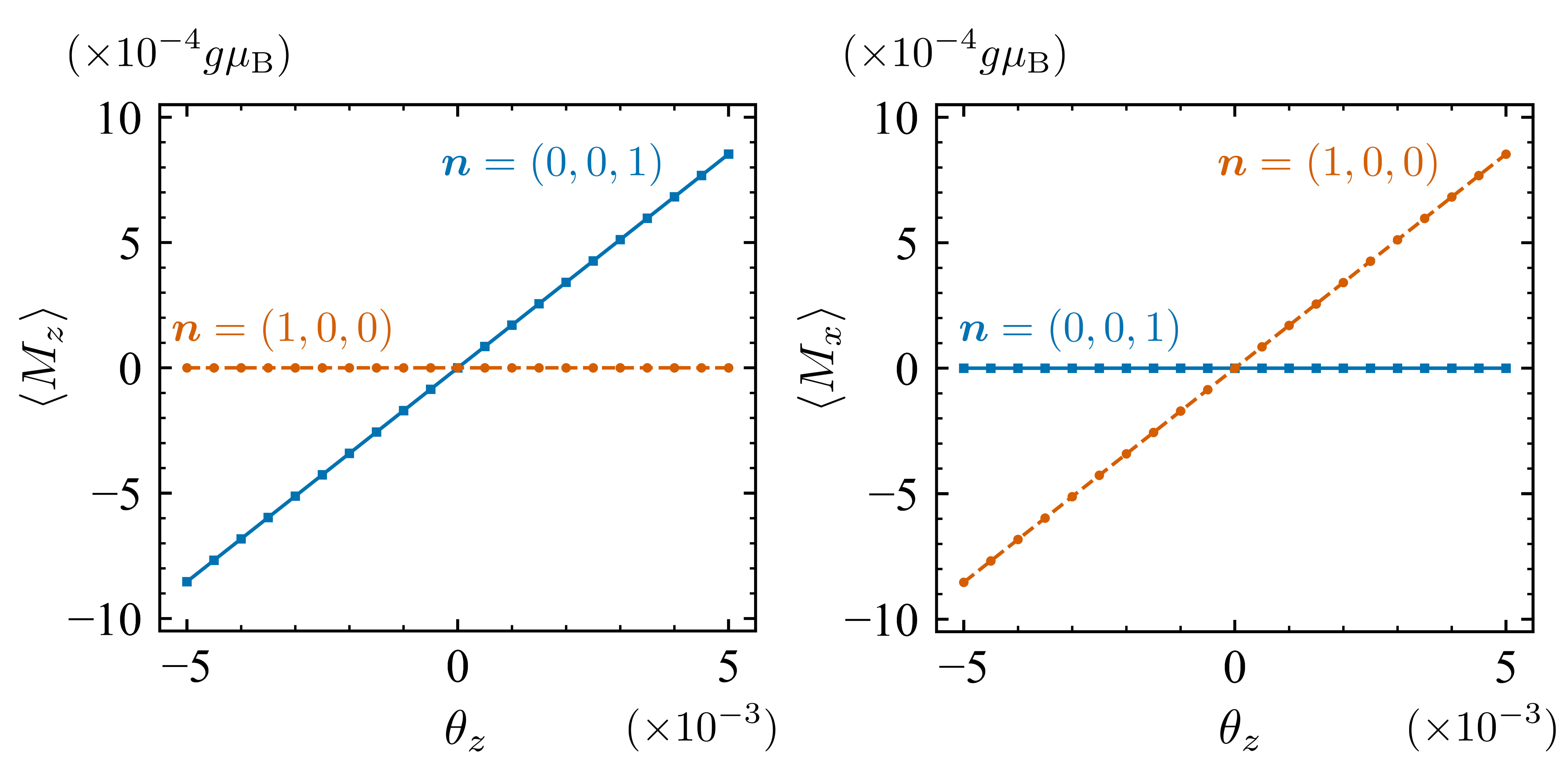}
\caption{ 
Induced spin magnetization $\langle M_z\rangle$ (left) and $\langle M_x\rangle$ (right) as functions of the local rotation $\theta_z$.
Blue solid and orange dashed plots correspond to the N\'eel vectors $\bm n=(0,0,1)$ and $(1,0,0)$, respectively.
}
\label{fig:magnetization}
\end{figure}

Figure~\ref{fig:magnetization} shows $\langle M_z\rangle$ and $\langle M_x\rangle$ as functions of $\theta_z$ for $\bm n=(0,0,1)$ and $(1,0,0)$.
For $\bm n=(0,0,1)$, a finite $\langle M_z\rangle$ develops linearly with $\theta_z$ in the small-rotation regime, whereas $\langle M_x\rangle$ vanishes.
For $\bm n=(1,0,0)$, the response appears in $\langle M_x\rangle$, with $\langle M_z\rangle=0$.
The induced magnetization is therefore parallel to the N\'eel vector.
Without SOC, the Hamiltonians for different N\'eel-vector orientations are related by a global spin rotation, so the longitudinal response is independent of the orientation of $\bm n$.
Thus, $\theta_z$ specifies the rotation in real space, while the induced magnetization follows the spin direction $\bm n$.
The signed longitudinal magnetization, $\langle M_S\rangle=\bm n\cdot\langle\bm M\rangle$,
is linear in $\theta_z$ for small rotations, consistent with the symmetry criterion based on the active $G_z^{\rm(s)}$.

We finally discuss experimental probes of local-rotation-induced magnetization.
Although local rotation is difficult to apply independently of other deformations, it naturally accompanies simple shear.
For example, the displacement fields $\bm u^{(1)}=(\gamma y,0,0)$ and $\bm u^{(2)}=(0,\gamma x,0)$ produce the same symmetric shear strain, $\epsilon_{xy}=\gamma/2$, but opposite local rotations, $\theta_z=-\gamma/2$ and $+\gamma/2$, respectively.
If these deformations generate corresponding opposite internal rotations, comparing their magnetic responses provides a way to distinguish the rotational contribution from conventional piezomagnetism. 
For a fixed magnetic domain and to linear order in $\gamma$, the symmetric-strain contribution is unchanged, whereas the rotational contribution reverses sign.
The half-sum and half-difference of the induced magnetizations therefore isolate the symmetric-strain and rotational contributions, respectively.
In $g$- and $i$-wave altermagnets where linear piezomagnetism is forbidden without SOC, only the rotational channel contributes at this order.
This comparison also applies when both responses are allowed, as in some $d$-wave altermagnets or when SOC permits additional piezomagnetic couplings.

A complementary approach is to probe the converse magnetomechanical response.
The same equilibrium coupling allows a magnetic field to induce ferroaxial order.
Specifically, a field applied along the collinear spin axis can induce a uniform internal rotational distortion characterized by an orbital ET dipole, provided that the corresponding mode can relax.
Detecting this field-induced distortion with structural probes would provide an alternative signature of the coupling mediated by the spin ET dipole.

In summary, we have identified a nonrelativistic magnetomechanical response in which an internal lattice rotation induces a net spin magnetization in altermagnets.
Collinear spin-point-group symmetry and the spin-multipole representation establish an active spin ET dipole as the criterion for this linear response.
The spin ET dipole is forbidden by either $\mathcal T\tau$ or $\mathcal{PT}$ symmetry, restricting the response to the altermagnetic class considered here.
Our systematic classification identifies allowed SPGs in the $d$-, $g$-, and $i$-wave classes, including $g$- and $i$-wave cases where linear piezomagnetism is forbidden. 
Microscopic calculations for a tetragonal $g$-wave model without SOC demonstrate a magnetization linear in $\theta_z$ and parallel to the N\'eel vector, consistent with the active $G_z^{\rm(s)}$.
These results establish internal lattice rotation as a distinct symmetry channel for nonrelativistic magnetization beyond conventional coupling to symmetric strain.

\begin{acknowledgments}
We thank R. Oishi for valuable discussions on possible experimental realizations of the proposed effect.
This research was supported by JSPS KAKENHI Grant Numbers JP22H00101, JP23H04869, and JP26K22277, and by JST CREST (JPMJCR23O4 and JPMJCR2641) and JST FOREST (JPMJFR2366). 
\end{acknowledgments}

\bibliography{ref}
\end{document}


\title{
Supplemental Material for\texorpdfstring{\\}{ }
``Nonrelativistic Magnetization from Static Local Rotation in Altermagnets''}
\author{Yuuki Ogawa}
\author{Satoru Hayami}
\affiliation{Graduate School of Science, Hokkaido University, Sapporo 060-0810, Japan}
\maketitle

\begin{figure}[!htbp]
\centering
\includegraphics[width=0.3\linewidth]{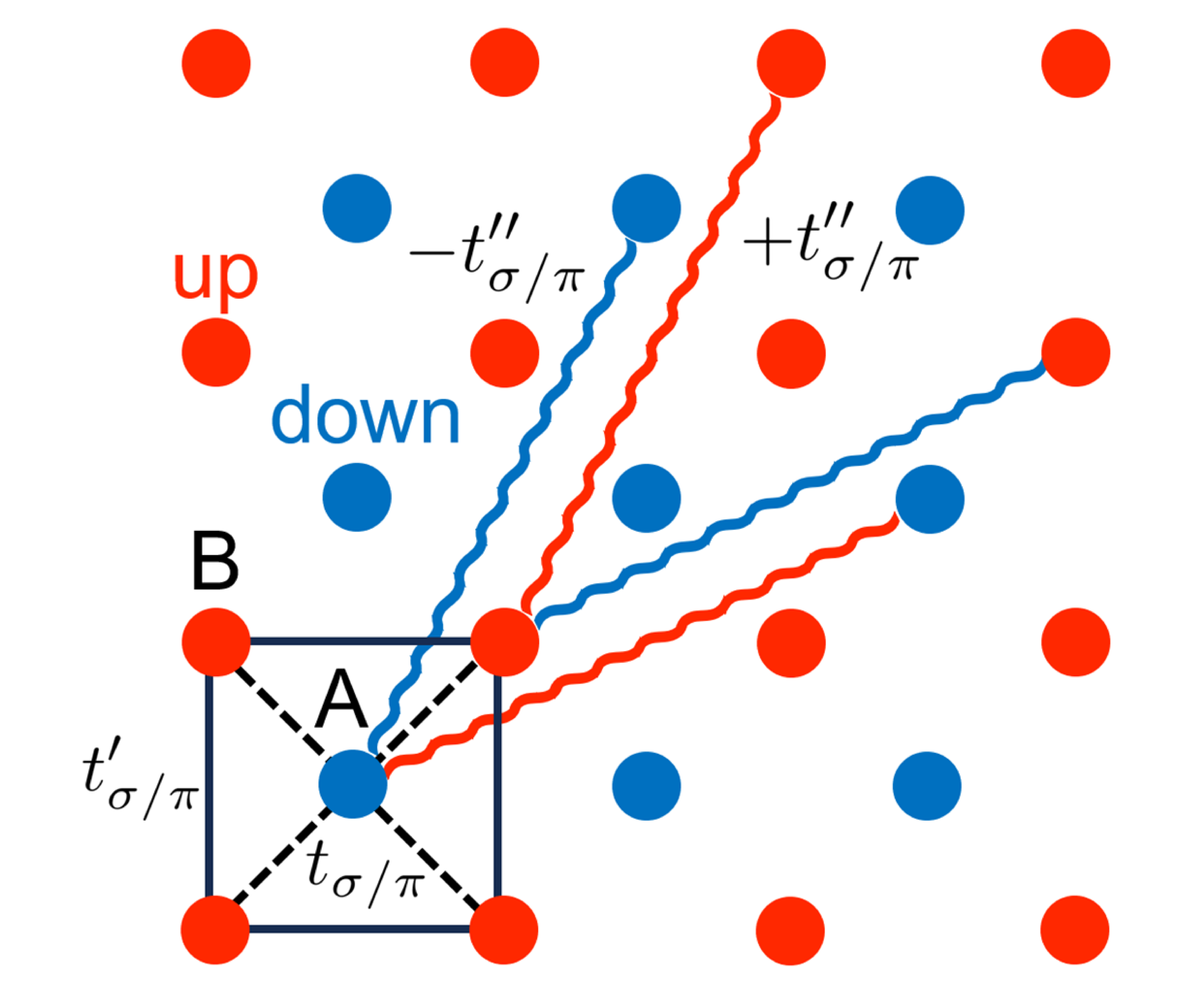}
\caption{Schematic illustration of the two-sublattice tetragonal $g$-wave altermagnetic model.}
\label{fig:suppl_model}
\end{figure}

\section{Model and hopping modulation}
\label{sec:model}

We consider $p_x$ and $p_y$ electrons on a tetragonal lattice with two sublattices, $\alpha=\mathrm A,\mathrm B$, as illustrated in Fig.~\ref{fig:suppl_model}. 
The lattice constant is $a$.
The undistorted collinear magnetic state has the nontrivial spin point group $\mathcal G_{\rm NT}={}^1 4{}^{\bar1}m{}^{\bar1}m$.
The Hamiltonian is $H=H_{\mathrm{hop}}+H_{\mathrm{MF}}$, with
\begin{align}
H_{\rm hop}
&=
\sum_{ij,\alpha\beta,\mu\nu}
\left[
E_{\mu\nu}^{i\alpha,j\beta}
+
\delta E_{\mu\nu}^{i\alpha,j\beta} (\theta_z)
\right]
c_{i\alpha\mu}^{\dagger}c_{j\beta\nu},
\label{eq:model_hop}
\\
H_{\rm MF}
&=
h\sum_{i,\mu}
\left(
c_{i{\rm A}\mu}^{\dagger}\bm n\cdot\bm\sigma \, c_{i{\rm A}\mu}
-
c_{i{\rm B}\mu}^{\dagger}\bm n\cdot\bm\sigma \, c_{i{\rm B}\mu}
\right).
\end{align}
Below, we specify the undeformed hopping amplitudes
$E_{\mu\nu}^{i\alpha,j\beta}$ and the phenomenological modulation
$\delta E_{\mu\nu}^{i\alpha,j\beta}(\theta_z)$ associated with the
internal ligand-rotation mode introduced in the main text.
The modulation is retained to first order in the local rotation
$\theta_z$ about the $z$ axis.
We take the same relative ligand rotation $\theta_z$ in every unit cell, keeping the magnetic-site lattice and primitive translation vectors fixed.
All hopping terms are spin independent, and neither macroscopic symmetric strain nor SOC is included.

For a bond vector $\bm R=R(l,m)$ between magnetic sites, where $R=|\bm R|$ and $(l,m)$ are the direction cosines, we parametrize the hopping amplitudes in the undeformed lattice using the Slater--Koster form~\cite{Slater1954}:
\begin{align}
 E_{xx}(\bm R)&=-l^2t_\sigma-(1-l^2)t_\pi, \\
 E_{yy}(\bm R)&=-m^2t_\sigma-(1-m^2)t_\pi, \\
 E_{xy}(\bm R)&=E_{yx}(\bm R)=-lm(t_\sigma-t_\pi).
 \label{eq:sk}
\end{align}
Table~\ref{tab:hopping} lists the bond sets.
The Pauli matrices $\rho_i$, $\tau_i$, and $\sigma_i$ act in the sublattice, orbital, and spin spaces, respectively, and the subscript
$0$ denotes the identity matrix in each space.
We use $\rho_z=+1$ ($-1$) on sublattice $A$ ($B$) and
$\tau_z=+1$ ($-1$) for $p_x$ ($p_y$).
The sublattice matrices $P_b$ specify the sublattice dependence of
each bond set.
In particular, the longer-range bonds $\bm R_{3+}$ carry $P_{3+}=+\rho_z$,
whereas $\bm R_{3-}$ carry $P_{3-}=-\rho_z$.

\begin{table}[htbp]
\centering
\caption{Bonds and hopping parameters, including both bond directions.}
\label{tab:hopping}
\renewcommand{\arraystretch}{1.7}
\begin{tabular}{@{\hspace{3mm}}l@{\hspace{3mm}}l@{\hspace{3mm}}l@{\hspace{3mm}}l@{\hspace{3mm}}}
\hline\hline
$b$ & $\bm R_b$ & Hopping parameters & $P_b$\\
\hline
$1$ & $\frac{a}{\sqrt{2}} (\pm \frac{1}{\sqrt{2}}, \pm \frac{1}{\sqrt{2}})  , \
 \frac{a}{\sqrt{2}} (\pm \frac{1}{\sqrt{2}}, \mp \frac{1}{\sqrt{2}}) $ & $(t_\sigma,t_\pi )=(-1,1/3)$ & $\rho_x$\\
$2$ & $a(\pm1,0),\ a(0,\pm1)$ & $(t'_\sigma,t'_\pi )=(-1/2,1/6)$ & $\rho_0$
\\
$3+$ & $\sqrt{5}a (\pm \frac{2}{\sqrt{5}}, \pm \frac{1}{\sqrt{5}}), \sqrt{5}a (\pm \frac{1}{\sqrt{5}}, \mp \frac{2}{\sqrt{5}}) $ & $(t''_\sigma,t''_\pi )=(-1/10,1/30)$ & $+\rho_z$
\\
$3-$ & $\sqrt{5}a (\pm \frac{1}{\sqrt{5}}, \pm \frac{2}{\sqrt{5}}), \sqrt{5}a (\pm \frac{2}{\sqrt{5}}, \mp \frac{1}{\sqrt{5}}) $ & $(t''_\sigma,t''_\pi )=(-1/10,1/30)$ & $-\rho_z$
\\
\hline\hline
\end{tabular}
\end{table}

After Fourier transformation, the Hamiltonian is written as
\begin{align}
H=\sum_{\bm k}c^\dagger_{\bm k}
\left[\mathcal H_0(\bm k)
+\delta\mathcal H(\bm k;\theta_z)\right]c_{\bm k}.
\label{eq:bloch}
\end{align}
The Bloch Hamiltonian of the undeformed system can be written
explicitly as
\begin{align}
\mathcal H_0(\bm k)
={}&\Biggl[
-2(t_\sigma+t_\pi) \cos\frac{k_xa}{2}\cos\frac{k_ya}{2} \, \rho_x \tau_0
+2(t_\sigma-t_\pi) \sin\frac{k_xa}{2}\sin\frac{k_ya}{2} \, \rho_x \tau_x
\nonumber\\
&\quad
-(t'_\sigma+t'_\pi) \left[ \cos(k_xa)+ \cos(k_ya) \right] \, \rho_0 \tau_0
-(t'_\sigma-t'_\pi) \left[ \cos(k_xa)- \cos(k_ya) \right] \, \rho_0 \tau_z
\nonumber\\
&\quad
+2(t''_\sigma+t''_\pi)
\left[
\sin(2k_xa)\sin(k_ya) -\sin(k_xa)\sin(2k_ya)
\right]
\,\rho_z \tau_0
\nonumber\\
&\quad
-\frac{8}{5}(t''_\sigma-t''_\pi)
\left[
\cos(2k_xa)\cos(k_ya)-\cos(k_xa)\cos(2k_ya)
\right]
\,\rho_z \tau_x
\nonumber\\
&\quad
+\frac{6}{5}(t''_\sigma-t''_\pi)
\left[
\sin(2k_xa)\sin(k_ya)+\sin(k_xa)\sin(2k_ya)
\right]
\,\rho_z \tau_z
\Biggr]\sigma_0
\nonumber\\
&+h\rho_z\tau_0(\bm n\cdot\bm\sigma).
\label{eq:h0}
\end{align}
This Hamiltonian exhibits the $g$-wave altermagnetic spin splitting
shown in the main text.

To model the internal rotation phenomenologically, we retain the rotation-induced modulation of the $b=1$ and $b=2$ hoppings to first order in $\theta_z$.
The resulting spin-independent perturbation is
\begin{align}
\delta\mathcal H(\bm k;\theta_z)
={}&-4\theta_z(t_\sigma-t_\pi)
\sin\frac{k_xa}{2}\sin\frac{k_ya}{2}
\,\rho_x \tau_z \sigma_0
\nonumber\\
&-2\theta_z(t'_\sigma-t'_\pi)
\left[\cos(k_xa)-\cos(k_ya)\right]
\,\rho_0 \tau_x \sigma_0.
\label{eq:rotation}
\end{align}
The longer-range hoppings are kept at their undeformed values in this minimal phenomenological parametrization, which represents different sensitivities of the effective hopping terms to the internal ligand rotation.

\begin{figure}[!ht]
\centering
\includegraphics[width=0.4\linewidth]{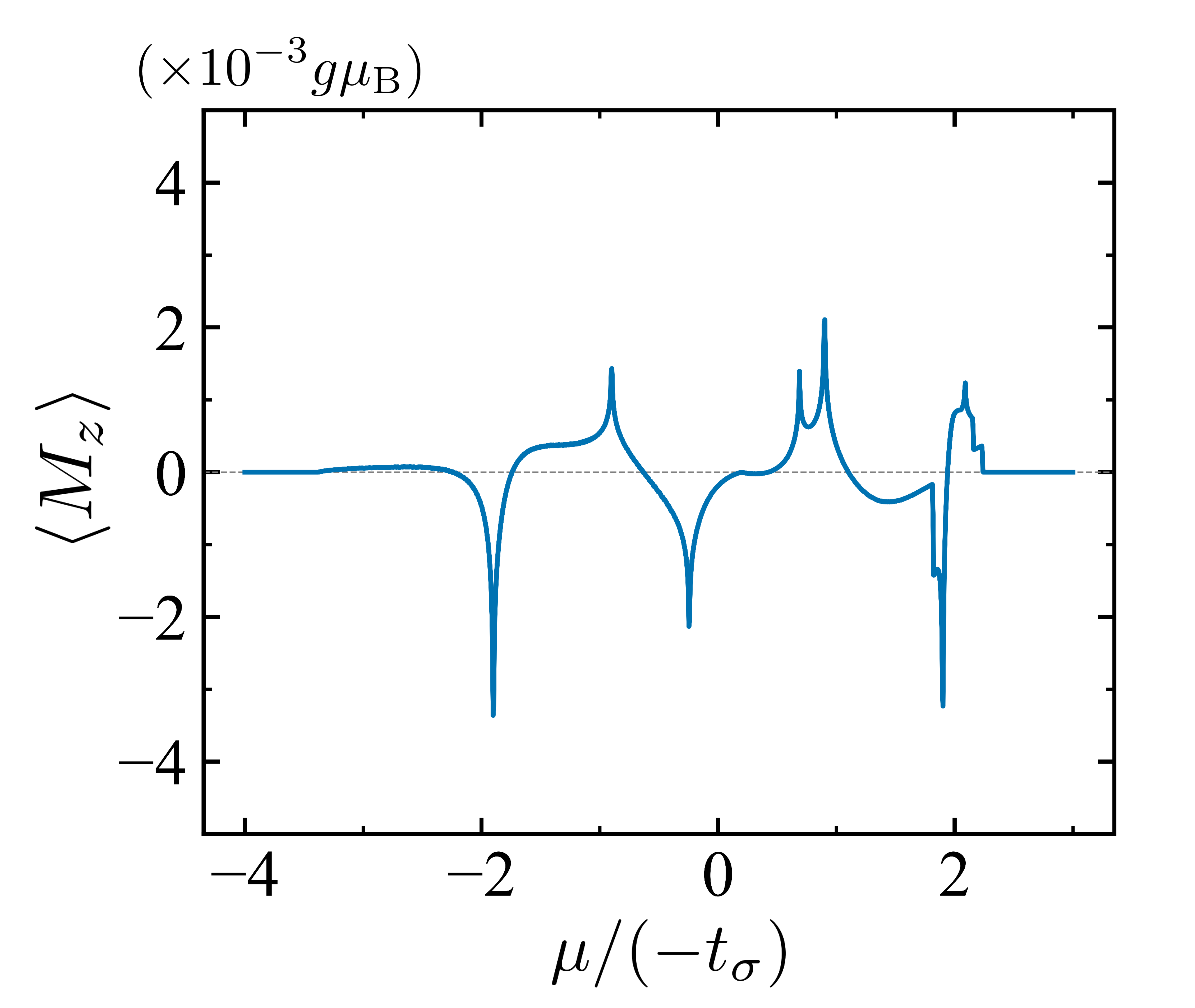}
\caption{
Chemical-potential dependence of the induced spin magnetization per unit cell, $\langle M_z\rangle$, for
$\theta_z=0.005$, $\bm n=(0,0,1)$, $h/(-t_\sigma)=0.5$, and
$k_{\rm B}T/(-t_\sigma)=10^{-3}$.
}
\label{fig:suppl_mu}
\end{figure}

We evaluate the induced spin magnetization per unit cell using the definition given in the main text.
Figure~\ref{fig:suppl_mu} shows the chemical-potential dependence of
$\langle M_z\rangle$ for $\theta_z=0.005$ and $\bm n=(0,0,1)$,
with $h/(-t_\sigma)=0.5$ and $k_{\rm B}T/(-t_\sigma)=10^{-3}$.

\section{Spin-point-group character table}
\label{sec:symmetry}

Table~\ref{table:Litvin149collinear} lists the characters and corresponding multipoles for the collinear spin point group~\cite{Ogawa2026_SPGclassification}
\begin{align}
 \mathcal G
 =\mathcal G_{\mathrm{SO}}^\infty\times{}^1 4\,{}^{\bar1}m\,{}^{\bar1}m 
 =\mathrm{SO(2)}\rtimes( {}^1 4 + [\theta \,\|\, IC_{2x}] {}^1 4 + [\theta 2_{\perp\bm{n}} \,\|\, E]( {}^1 4 + [\theta \,\|\, IC_{2x}] {}^1 4 ) ),
 \label{eq:spg_operations}
\end{align}
in which the rank-4 spin electric multipole $Q_{4z}^{\alpha(s)}$,
associated with the $g$-wave momentum-space basis
$k_xk_y(k_x^2-k_y^2)\sigma$,
belongs to the totally symmetric representation $\mathrm A^+$.

The longitudinal spin magnetization $M_S\sim Q_0^{\rm(s)}$ and local rotation $\theta_z\sim G_z^{\rm(o)}$ both transform as $\mathrm A^-$, allowing a linear coupling.
Equivalently, $G_z^{\rm(s)}$ belongs to the totally symmetric representation $\mathrm A^+$, consistent with the criterion in the main text.
No symmetric-strain component transforms as $\mathrm A^-$; consequently, linear piezomagnetism is forbidden.

\begin{table*}[!ht]
\caption{
Characters of the irreducible representations (IRREPs) and corresponding multipoles up to rank four for $\mathcal G$ in Eq.~\eqref{eq:spg_operations}. 
Here $2C'_{2x}=\{C_{2x},C_{2y}\}$ and $2C''_2=\{C_{2[110]},C_{2[1\bar10]}\}$.
$Q$, $M$, $G$, and $T$ denote electric (E), magnetic (M), electric-toroidal (ET), and magnetic-toroidal (MT) multipoles, respectively, while the superscripts $(\mathrm o)$ and $(\mathrm s)$ denote orbital and spin multipoles defined in the main text. 
For the one-dimensional IRREPs, the superscripts $+$ and $-$ indicate transformation eigenvalues $+1$ and $-1$ under the antiunitary operation $[\theta \,\|\, IC_{2x}]$.
The absence [presence] of a bar over the IRREPs indicates parity +1 [$-1$] under 
$[\theta 2_{\perp\bm{n}} \,\|\, E]$. 
}
\label{table:Litvin149collinear}
\begin{tabular}{|c|c|c|c|c|c|c|c|c|}
\hline\hline
IRREP & \rotatebox{90}{$[E \,\|\, E]$} & \rotatebox{90}{$[E \,\|\, 2C_{4z}]$} & \rotatebox{90}{$[E \,\|\, C_{2z}]$} 
& \rotatebox{90}{$[\theta \,\|\, 2IC^{\prime}_{2x}]$} 
& \rotatebox{90}{$[\theta \,\|\, 2IC^{\prime\prime}_{2}]$} & \rotatebox{90}{$[\theta 2_{\perp \bm{n}} \,\|\, E]$} & E, M & ET, MT 
\\
\hline
$\mathrm{A}^{+}$ 
& $1$ & $1$ & $1$ & $1$ & $1$ & $1$ 
& $Q_{0}^{\mathrm{(o)}}$, $Q_{z}^{\mathrm{(o)}}$, $Q_{u}^{\mathrm{(o)}}$, $Q_{z}^{\alpha \mathrm{(o)}}$, $Q_{4}^{\mathrm{(o)}}$, $Q_{4u}^{\mathrm{(o)}}$, $Q_{4z}^{\alpha \mathrm{(s)}}$ 
& $G_{4z}^{\alpha \mathrm{(o)}}$, $G_{0}^{\mathrm{(s)}}$, $G_{z}^{\mathrm{(s)}}$, $G_{u}^{\mathrm{(s)}}$, $G_{z}^{\alpha \mathrm{(s)}}$, $G_{4}^{\mathrm{(s)}}$, $G_{4u}^{\mathrm{(s)}}$ 
\\
$\bar{\mathrm{A}}^{+}$ 
& $1$ & $1$ & $1$ & $1$ & $1$ & $-1$ 
& $M_{0}^{\mathrm{(o)}}$, $M_{z}^{\mathrm{(o)}}$, $M_{u}^{\mathrm{(o)}}$, $M_{z}^{\alpha \mathrm{(o)}}$, $M_{4}^{\mathrm{(o)}}$, $M_{4u}^{\mathrm{(o)}}$, $M_{4z}^{\alpha \mathrm{(s)}}$ 
& $T_{4z}^{\alpha \mathrm{(o)}}$, $T_{0}^{\mathrm{(s)}}$, $T_{z}^{\mathrm{(s)}}$, $T_{u}^{\mathrm{(s)}}$, $T_{z}^{\alpha \mathrm{(s)}}$, $T_{4}^{\mathrm{(s)}}$, $T_{4u}^{\mathrm{(s)}}$ 
\\
\hline
$\mathrm{A}^{-}$ 
& $1$ & $1$ & $1$ & $-1$ & $-1$ & $1$ 
& $Q_{4z}^{\alpha \mathrm{(o)}}$, $Q_{0}^{\mathrm{(s)}}$, $Q_{z}^{\mathrm{(s)}}$, $Q_{u}^{\mathrm{(s)}}$, $Q_{z}^{\alpha \mathrm{(s)}}$, $Q_{4}^{\mathrm{(s)}}$, $Q_{4u}^{\mathrm{(s)}}$ 
& $G_{0}^{\mathrm{(o)}}$, $G_{z}^{\mathrm{(o)}}$, $G_{u}^{\mathrm{(o)}}$, $G_{z}^{\alpha \mathrm{(o)}}$, $G_{4}^{\mathrm{(o)}}$, $G_{4u}^{\mathrm{(o)}}$, $G_{4z}^{\alpha \mathrm{(s)}}$ 
\\
$\bar{\mathrm{A}}^{-}$ 
& $1$ & $1$ & $1$ & $-1$ & $-1$ & $-1$ 
& $M_{4z}^{\alpha \mathrm{(o)}}$, $M_{0}^{\mathrm{(s)}}$, $M_{z}^{\mathrm{(s)}}$, $M_{u}^{\mathrm{(s)}}$, $M_{z}^{\alpha \mathrm{(s)}}$, $M_{4}^{\mathrm{(s)}}$, $M_{4u}^{\mathrm{(s)}}$ 
& $T_{0}^{\mathrm{(o)}}$, $T_{z}^{\mathrm{(o)}}$, $T_{u}^{\mathrm{(o)}}$, $T_{z}^{\alpha \mathrm{(o)}}$, $T_{4}^{\mathrm{(o)}}$, $T_{4u}^{\mathrm{(o)}}$, $T_{4z}^{\alpha \mathrm{(s)}}$ 
\\
\hline
$\mathrm{B}^{+}$ 
& $1$ & $-1$ & $1$ & $1$ & $-1$ & $1$ 
& $Q_{v}^{\mathrm{(o)}}$, $Q_{z}^{\beta \mathrm{(o)}}$, $Q_{4v}^{\mathrm{(o)}}$, $Q_{xy}^{\mathrm{(s)}}$, $Q_{xyz}^{\mathrm{(s)}}$, $Q_{4z}^{\beta \mathrm{(s)}}$ 
& $G_{xy}^{\mathrm{(o)}}$, $G_{xyz}^{\mathrm{(o)}}$, $G_{4z}^{\beta \mathrm{(o)}}$, $G_{v}^{\mathrm{(s)}}$, $G_{z}^{\beta \mathrm{(s)}}$, $G_{4v}^{\mathrm{(s)}}$ 
\\
$\bar{\mathrm{B}}^{+}$ 
& $1$ & $-1$ & $1$ & $1$ & $-1$ & $-1$ 
& $M_{v}^{\mathrm{(o)}}$, $M_{z}^{\beta \mathrm{(o)}}$, $M_{4v}^{\mathrm{(o)}}$, $M_{xy}^{\mathrm{(s)}}$, $M_{xyz}^{\mathrm{(s)}}$, $M_{4z}^{\beta \mathrm{(s)}}$ 
& $T_{xy}^{\mathrm{(o)}}$, $T_{xyz}^{\mathrm{(o)}}$, $T_{4z}^{\beta \mathrm{(o)}}$, $T_{v}^{\mathrm{(s)}}$, $T_{z}^{\beta \mathrm{(s)}}$, $T_{4v}^{\mathrm{(s)}}$ 
\\
\hline
$\mathrm{B}^{-}$ 
& $1$ & $-1$ & $1$ & $-1$ & $1$ & $1$ 
& $Q_{xy}^{\mathrm{(o)}}$, $Q_{xyz}^{\mathrm{(o)}}$, $Q_{4z}^{\beta \mathrm{(o)}}$, $Q_{v}^{\mathrm{(s)}}$, $Q_{z}^{\beta \mathrm{(s)}}$, $Q_{4v}^{\mathrm{(s)}}$ 
& $G_{v}^{\mathrm{(o)}}$, $G_{z}^{\beta \mathrm{(o)}}$, $G_{4v}^{\mathrm{(o)}}$, $G_{xy}^{\mathrm{(s)}}$, $G_{xyz}^{\mathrm{(s)}}$, $G_{4z}^{\beta \mathrm{(s)}}$ 
\\
$\bar{\mathrm{B}}^{-}$ 
& $1$ & $-1$ & $1$ & $-1$ & $1$ & $-1$ 
& $M_{xy}^{\mathrm{(o)}}$, $M_{xyz}^{\mathrm{(o)}}$, $M_{4z}^{\beta \mathrm{(o)}}$, $M_{v}^{\mathrm{(s)}}$, $M_{z}^{\beta \mathrm{(s)}}$, $M_{4v}^{\mathrm{(s)}}$ 
& $T_{v}^{\mathrm{(o)}}$, $T_{z}^{\beta \mathrm{(o)}}$, $T_{4v}^{\mathrm{(o)}}$, $T_{xy}^{\mathrm{(s)}}$, $T_{xyz}^{\mathrm{(s)}}$, $T_{4z}^{\beta \mathrm{(s)}}$ 
\\
\hline
$\mathrm{E}$ 
& $2$ & $0$ & $-2$ & $0$ & $0$ & $2$ 
& 
\{$Q_{x}^{\mathrm{(o)}}$, $Q_{y}^{\mathrm{(o)}}$\}, 
\{$Q_{yz}^{\mathrm{(o)}}$, $Q_{zx}^{\mathrm{(o)}}$\}, 
& 
\{$G_{x}^{\mathrm{(o)}}$, $G_{y}^{\mathrm{(o)}}$\}, 
\{$G_{yz}^{\mathrm{(o)}}$, $G_{zx}^{\mathrm{(o)}}$\}, 
\\
&  &  &  &  &  &
&
\{$Q_{x}^{\alpha \mathrm{(o)}}$, $Q_{y}^{\alpha \mathrm{(o)}}$\}, 
\{$Q_{x}^{\beta \mathrm{(o)}}$, $Q_{y}^{\beta \mathrm{(o)}}$\}, 
&
\{$G_{x}^{\alpha \mathrm{(o)}}$, $G_{y}^{\alpha \mathrm{(o)}}$\}, 
\{$G_{x}^{\beta \mathrm{(o)}}$, $G_{y}^{\beta \mathrm{(o)}}$\}, 
\\
&  &  &  &  &  &
&
\{$Q_{4x}^{\alpha \mathrm{(o)}}$, $Q_{4y}^{\alpha \mathrm{(o)}}$\}, 
\{$Q_{4x}^{\beta \mathrm{(o)}}$, $Q_{4y}^{\beta \mathrm{(o)}}$\}, 
&
\{$G_{4x}^{\alpha \mathrm{(o)}}$, $G_{4y}^{\alpha \mathrm{(o)}}$\}, 
\{$G_{4x}^{\beta \mathrm{(o)}}$, $G_{4y}^{\beta \mathrm{(o)}}$\}, 
\\
&  &  &  &  &  &
&
\{$Q_{x}^{\mathrm{(s)}}$, $Q_{y}^{\mathrm{(s)}}$\}, 
\{$Q_{yz}^{\mathrm{(s)}}$, $Q_{zx}^{\mathrm{(s)}}$\}, 
&
\{$G_{x}^{\mathrm{(s)}}$, $G_{y}^{\mathrm{(s)}}$\}, 
\{$G_{yz}^{\mathrm{(s)}}$, $G_{zx}^{\mathrm{(s)}}$\},
\\
&  &  &  &  &  &
&
\{$Q_{x}^{\alpha \mathrm{(s)}}$, $Q_{y}^{\alpha \mathrm{(s)}}$\}, 
\{$Q_{x}^{\beta \mathrm{(s)}}$, $Q_{y}^{\beta \mathrm{(s)}}$\}, 
&
\{$G_{x}^{\alpha \mathrm{(s)}}$, $G_{y}^{\alpha \mathrm{(s)}}$\}, 
\{$G_{x}^{\beta \mathrm{(s)}}$, $G_{y}^{\beta \mathrm{(s)}}$\}, 
\\
&  &  &  &  &  &
&
\{$Q_{4x}^{\alpha \mathrm{(s)}}$, $Q_{4y}^{\alpha \mathrm{(s)}}$\}, 
\{$Q_{4x}^{\beta \mathrm{(s)}}$, $Q_{4y}^{\beta \mathrm{(s)}}$\} 
&
\{$G_{4x}^{\alpha \mathrm{(s)}}$, $G_{4y}^{\alpha \mathrm{(s)}}$\}, 
\{$G_{4x}^{\beta \mathrm{(s)}}$, $G_{4y}^{\beta \mathrm{(s)}}$\} 
\\
$\bar{\mathrm{E}}$ 
& $2$ & $0$ & $-2$ & $0$ & $0$ & $-2$ 
& 
\{$M_{x}^{\mathrm{(o)}}$, $M_{y}^{\mathrm{(o)}}$\}, 
\{$M_{yz}^{\mathrm{(o)}}$, $M_{zx}^{\mathrm{(o)}}$\}, 
& 
\{$T_{x}^{\mathrm{(o)}}$, $T_{y}^{\mathrm{(o)}}$\}, 
\{$T_{yz}^{\mathrm{(o)}}$, $T_{zx}^{\mathrm{(o)}}$\}, 
\\
&  &  &  &  &  &
&
\{$M_{x}^{\alpha \mathrm{(o)}}$, $M_{y}^{\alpha \mathrm{(o)}}$\}, 
\{$M_{x}^{\beta \mathrm{(o)}}$, $M_{y}^{\beta \mathrm{(o)}}$\}, 
&
\{$T_{x}^{\alpha \mathrm{(o)}}$, $T_{y}^{\alpha \mathrm{(o)}}$\}, 
\{$T_{x}^{\beta \mathrm{(o)}}$, $T_{y}^{\beta \mathrm{(o)}}$\}, 
\\
&  &  &  &  &  &
&
\{$M_{4x}^{\alpha \mathrm{(o)}}$, $M_{4y}^{\alpha \mathrm{(o)}}$\}, 
\{$M_{4x}^{\beta \mathrm{(o)}}$, $M_{4y}^{\beta \mathrm{(o)}}$\}, 
&
\{$T_{4x}^{\alpha \mathrm{(o)}}$, $T_{4y}^{\alpha \mathrm{(o)}}$\}, 
\{$T_{4x}^{\beta \mathrm{(o)}}$, $T_{4y}^{\beta \mathrm{(o)}}$\}, 
\\
&  &  &  &  &  &
&
\{$M_{x}^{\mathrm{(s)}}$, $M_{y}^{\mathrm{(s)}}$\}, 
\{$M_{yz}^{\mathrm{(s)}}$, $M_{zx}^{\mathrm{(s)}}$\}, 
&
\{$T_{x}^{\mathrm{(s)}}$, $T_{y}^{\mathrm{(s)}}$\}, 
\{$T_{yz}^{\mathrm{(s)}}$, $T_{zx}^{\mathrm{(s)}}$\}, 
\\
&  &  &  &  &  &
&
\{$M_{x}^{\alpha \mathrm{(s)}}$, $M_{y}^{\alpha \mathrm{(s)}}$\}, 
\{$M_{x}^{\beta \mathrm{(s)}}$, $M_{y}^{\beta \mathrm{(s)}}$\}, 
&
\{$T_{x}^{\alpha \mathrm{(s)}}$, $T_{y}^{\alpha \mathrm{(s)}}$\}, 
\{$T_{x}^{\beta \mathrm{(s)}}$, $T_{y}^{\beta \mathrm{(s)}}$\}, 
\\
&  &  &  &  &  &
&
\{$M_{4x}^{\alpha \mathrm{(s)}}$, $M_{4y}^{\alpha \mathrm{(s)}}$\}, 
\{$M_{4x}^{\beta \mathrm{(s)}}$, $M_{4y}^{\beta \mathrm{(s)}}$\} 
&
\{$T_{4x}^{\alpha \mathrm{(s)}}$, $T_{4y}^{\alpha \mathrm{(s)}}$\}, 
\{$T_{4x}^{\beta \mathrm{(s)}}$, $T_{4y}^{\beta \mathrm{(s)}}$\} 
\\
\hline
\hline
\end{tabular}
\end{table*}

\bibliography{ref}